\pdfoutput=1
\documentclass[10pt,pra,aps,superscriptaddress,nofootinbib,twocolumn,longbibliography]{revtex4-2}
\usepackage[T1]{fontenc}
\usepackage{amsmath,bbm}
\usepackage{amsthm}
\usepackage{amsmath}
\usepackage{latexsym}
\usepackage{amssymb}
\usepackage{float}
\usepackage{quantikz}
\usepackage{tikz}
\usepackage{graphicx}           
\usepackage{color}
\usepackage{xcolor}
\usepackage{mathpazo}
\usepackage{comment}
\usepackage{enumitem}
\usepackage{multirow}
\usepackage{setspace}
\usepackage{subcaption}
\usepackage[colorlinks=true,linkcolor=blue,citecolor=magenta,urlcolor=blue]{hyperref}
\usepackage{svg}

\newcommand{\be}{\begin{equation}}
\newcommand{\ee}{\end{equation}}
\newcommand{\bea}{\begin{eqnarray}}
\newcommand{\eea}{\end{eqnarray}}
\def\squareforqed{\hbox{\rlap{$\sqcap$}$\sqcup$}}
\def\qed{\ifmmode\squareforqed\else{\unskip\nobreak\hfil
\penalty50\hskip1em\null\nobreak\hfil\squareforqed
\parfillskip=0pt\finalhyphendemerits=0\endgraf}\fi}
\def\endenv{\ifmmode\;\else{\unskip\nobreak\hfil
\penalty50\hskip1em\null\nobreak\hfil\;
\parfillskip=0pt\finalhyphendemerits=0\endgraf}\fi}

\newcommand{\tr}{\text{Tr}}
\newcommand{\I}{\mathbbm{1}}

\makeatletter
\newtheorem*{rep@theorem}{\rep@title}
\newcommand{\newreptheorem}[2]{%
\newenvironment{rep#1}[1]{%
 \def\rep@title{#2 \ref{##1}}%
 \begin{rep@theorem}}%
 {\end{rep@theorem}}}
\makeatother

\newtheorem{thm}{Theorem}%[section]
\newreptheorem{thm}{Theorem}
\newtheorem{lemma}{Lemma}

\begin{document}
%%%%%%%%%%%%%%%%%%%%%%%%%%%%%%%%%%%%%%%%%%%%%%%%%%%%%%%%%%%%%%%%%%%

\title{Unbounded and collaboration-robust quantum advantage in many-to-one communication without shared entanglement}

\author{Satyaki Manna}
\author{Debashis Saha}
\affiliation{Department of Physics, School of Basic Sciences, Indian Institute of Technology Bhubaneswar, Odisha 752051, India}

%%%%%%%%%%%%%%%%%%%%%%%%%%%%%%%%%%%%%%%%%%%%%%%%%%%%%%%%%%%%%%%%%%%

\begin{abstract}
%Without shared entanglement, a qubit sent to a receiver who has no input of his own is no more useful than a classical bit. We show that this limitation not only disappears but becomes unbounded when many independent senders address a common receiver. 
We introduce a family of many-to-one communication tasks in which $N$ senders each hold two bits and transmit one bit or one qubit to a receiver without input, who must guess a parity that depends jointly on the inputs of all senders. We determine the optimal classical winning probability exactly for every $N$, allowing shared randomness among all parties. Product qubit states decoded by entangled basis measurement win with probability $\cos^2(\pi/8)$ for every $N$, whereas the optimal classical winning probability tends to $1/2$. Particularly, the ratio of quantum to classical biases grows as $2^{\lfloor N/2\rfloor-1/2}$. Moreover, the unbounded advantage persists even when the senders cooperate classically, which makes it genuinely multipartite. If any $r \le N-2$ senders cooperate, either by broadcasting their inputs to all other senders before communicating or by pooling their inputs in a coalition, the ratio remains at least $2^{\lfloor (N-r)/2\rfloor-1/2}$, even when the cooperating senders change from run to run. A coalition of all senders but one designated sender still cannot reproduce the quantum statistics.
\end{abstract}

\maketitle

%%%%%%%%%%%%%%%%%%%%%%%%%%%%%%%%%%%%%%%%%%%%%%%%%%%%%%%%%%%%%%%%%%% 

\section{Introduction}
Communication complexity is a cornerstone of information science, with ramifications for distributed computing, circuit and data-structure lower bounds, and streaming algorithms~\cite{Yao,DEWOLF,Nishan1997}. When the parties communicate with quantum systems, certain distributed tasks require less communication, sometimes exponentially less~\cite{buhrman_rmp10,saha2023,PhysRevResearch.2.013326,Rout-prr,Manna-prr}. 
In the standard setting of one sender and one receiver without shared entanglement, however, these advantages hinge on the receiver having an input of his own, i.e., on his freedom to choose among incompatible decoding measurements. If the receiver has no input, a qubit is no more useful than a bit once shared randomness is allowed~\cite{fw}.

This limitation disappears in networks. Consider many independent senders who each encode their input into a physical system and send it to a single receiver, who has no input and performs a fixed joint measurement on all the systems he receives. Even though no entanglement is shared among the parties, the receiver's ability to decode the systems jointly yields statistics that no classical strategy with the same message size can reproduce~\cite{vertesi_11,bennet_14,bowles_15,chakraborty_mac25,doolittle_24,bhaumik}. Such many-to-one advantages have been used to certify entangled measurements~\cite{vertesi_11,bennet_14,bhaumik}, to witness dimension in networks~\cite{bowles_15,doolittle_24}, and to obtain foundational results~\cite{Pusey_2012,pandit2025}.

A central question is how quantum advantages scale with the number of parties. With shared entanglement, the picture is well developed. Multipartite entanglement reduces the communication needed to compute distributed functions~\cite{cleve_buhrman97,buhrman_cleve_vandam01,Buhrman1999}, and the Greenberger--Horne--Zeilinger (GHZ) type correlations give rise to communication tasks with an advantage that grows with the number of parties~\cite{Brukner_04,tavakoli_q20,chakraborty_ghz25,chakraborty_dewolf26}. %Without entanglement, much less is known. 
Quantum fingerprinting provides an exponential reduction of communication for two senders~\cite{QF}. 
Much less is known, however, about entanglement-free many-to-one communication to a receiver without input, and in particular about whether its advantage can grow with the number of senders.

Furthermore, a large multiparty advantage does not, by itself, guarantee that the advantage is genuinely multiparty, i.e., that all parties contribute. It may stem from a subset of them. A natural test is to strengthen the classical setting by allowing cooperation among the senders with shared randomness and to ask whether the advantage survives. 
In Bell scenarios, this idea underlies the notion of genuine multipartite nonlocality~\cite{Svetlichny1987,seevnick,Collins2002,mermin,ardehali,Bancal_11}. In communication networks, recent work on topology-independent quantum advantages takes a similar approach, though in simpler settings~\cite{pandit26}. 
That leaves a harder question open: can a quantum advantage be both unbounded with the number of senders and robust to classical cooperation among them?

In this work, we answer both questions in the affirmative. We introduce a family of tasks in which $N$ senders each hold two bits and send one bit, or one qubit, to a receiver without input. The task has a simple operational meaning as a guessing game: the receiver selects an $(N-1)$-bit context and has to guess a parity that depends jointly on the inputs of all senders. We determine the optimal classical value exactly for every $N$, allowing arbitrary shared randomness. A single quantum strategy, in which each sender prepares one of four equatorial qubit states and the receiver measures in the $N$-qubit GHZ basis, wins the game with probability $\cos^2(\pi/8)$ for every $N$, whereas the optimal classical winning probability tends to $1/2$. The ratio of quantum to classical biases thus grows as $2^{\lfloor N/2\rfloor-1/2}$, without bound. We then let the senders cooperate classically before the communication: any $r \le N-2$ senders may broadcast their inputs to all the senders, or form a coalition that chooses its $r$ bits jointly, and the cooperating senders may change from run to run. In all cases, the optimal classical bias is $2^{-\lfloor (N-r)/2\rfloor}$, so the same quantum strategy retains an advantage of at least $2^{\lfloor (N-r)/2\rfloor-1/2}$, unbounded in $N$ for every fixed $r$. Remarkably, it even survives a coalition of all senders but one designated sender. 

\section{N-senders $1$-receiver communication}\label{II}
First, we introduce the notation $[K]:=\{1,\ldots,K\}$ for any positive integer $K$.
We consider a multipartite communication scenario consisting of $N$ senders, denoted by Alice$_n$ for $n\in[N]$, and a single receiver, Bob. Each Alice$_n$ receives an input $x_n\in[X_n]$ and sends a message to Bob that depends on her input. Bob does not receive any input. Upon receiving all the messages from the senders, Bob applies a fixed decoding strategy and produces an output $z\in[Z]$.
The communication task is subject to the constraint that no sender is allowed to transmit a system of dimension greater than $d=2$ to Bob. Such a communication scenario generates correlations between the senders and the receiver, which are completely characterized by the conditional probabilities
$p(z|\vec{x}),$
where $\vec{x}=(x_1,\ldots,x_N)$ denotes the collection of inputs received by all the senders. Once all correlation statistics are collected, the receiver calculates the success merit, which evaluates the overall performance of the communication protocol.
Throughout this work, we consider success merits that are linear in the observed probabilities,
\begin{equation}\label{merit_general}
\mathcal{S} = \sum_{\vec{x},z} c(\vec{x},z)\, p\bigl(z \,\big|\, \vec{x}\bigr),
\end{equation}
where $c(\vec{x},z)$ are real weights associated with the probabilitiesa. %Since $\sum_z p(z|\vec x)=1$, the merit can never exceed its algebraic maximum $\sum_{\vec x}\max_z c(\vec x,z)$.

\subsection{Classical communication without collaboration}
Each Alice$_n$ transmits a bit $m_n$ depending on her input $x_n$, i.e., $m_n$ cannot take more than $2$ values. In the most general classical strategy, all the parties, senders and receiver alike, share a random variable $\lambda$ distributed according to $\pi(\lambda)$, independently of the inputs. The encoding of Alice$_n$ is described by probability distributions $\{p_e(m_n|x_n,\lambda)\}$ with $\sum_{m_n} p_e(m_n|x_n,\lambda)=1$, and the decoding of Bob by probability distributions $\{p_d(z|\vec m,\lambda)\}$ over his output given all the messages $\vec{m}=(m_1,m_2,\cdots,m_N)$, with $\sum_z p_d(z|\vec{m},\lambda)=1$. The resulting conditional probability is
\begin{equation}\label{p_classical_SR}
p(z|\vec{x}) = \sum_\lambda\pi(\lambda)\sum_{\vec{m}}p_d(z|\vec{m},\lambda)\prod_{n=1}^N p_e(m_n|x_n,\lambda).
\end{equation}
Since the merit~\eqref{merit_general} is linear in $p(z|\vec x)$, we have $\mathcal S[p]=\sum_\lambda\pi(\lambda)\,\mathcal S[p_\lambda]\le\max_\lambda\mathcal S[p_\lambda]$, where $p_\lambda$ denotes the behavior obtained for a fixed value of $\lambda$. Hence shared randomness cannot increase the merit, and it suffices to consider strategies without $\lambda$. Consequently, the classical value of the merit is
\bea \label{scd}
\mathcal{S}_C &=& \max_{\substack{\{p_e(m_n|x_n)\},\\ \{p_d(z|\vec{m})\} }} \sum_{\vec{x},z} c(\vec{x},z)\sum_{\vec{m}}p_d(z|\vec{m})\prod_{n=1}^N p_e(m_n|x_n). \nonumber\\
\eea
For each $\vec{m}$, $\sum_z p_d(z|\vec{m})=1$, therefore, we can write the above expression as
\bea\label{sc}
\mathcal{S}_C &=& \max_{\substack{\{p_e(m_n|x_n)\}}}\sum_{\vec{m}}\max_{z}\Bigg\{\sum_{\vec{x}} c(\vec{x},z)\prod_{n=1}^N p_e(m_n|x_n)\Bigg\}.\nonumber\\
\eea
For a fixed decoding, the merit is multilinear in the encoding probabilities: it is linear in the encoding of each sender when the encodings of the other senders are held fixed. The maximum over $z$ of linear functions is convex, and a convex function on a polytope attains its maximum at a vertex. Applying this argument to one sender at a time, it suffices to consider deterministic encodings, i.e., $p_e(m_n|x_n)=0$ or $1$. The same two arguments, linearity in $p(z|\vec x)$ and convexity in each encoding, apply verbatim to the cooperative models below.

\subsection{Classical communication with $r$ broadcasting senders}
In the second classical scenario, a set $\mathcal B\subseteq[N]$ of $r=|\mathcal B|$ senders, $1\le r\le N-1$, broadcast their complete inputs $\vec x_{\mathcal B}=(x_i)_{i\in\mathcal B}$ to all the senders before the communication. Each sender still sends a single bit to Bob, but her message may now depend on the broadcast inputs. The broadcasting senders, who hear each other, encode with $p_e(m_i|\vec x_{\mathcal B},\lambda)$, $i\in\mathcal B$, and the remaining senders with $p_e(m_n|\vec x_{\mathcal B},x_n,\lambda)$, $n\notin\mathcal B$, so that
\bea\label{p_broadcast}
p(z|\vec x)&=&\sum_\lambda\pi(\lambda)\sum_{\vec m}p_d(z|\vec m,\lambda)\prod_{i\in\mathcal B}p_e(m_i|\vec x_{\mathcal B},\lambda)\nonumber\\
&&\times\prod_{n\notin\mathcal B}p_e(m_n|\vec x_{\mathcal B},x_n,\lambda).
\eea
If every sender has four possible inputs, each non-broadcasting sender effectively has $4^{r+1}$ possible inputs. We denote by $\mathcal S_C^{(\mathcal B)}$ the classical value for a given set $\mathcal B$, obtained as in Eq.~\eqref{sc} with the encodings of Eq.~\eqref{p_broadcast}, and define the value against the strongest set of $r$ broadcasting senders,
\begin{equation}\label{sc_br_def}
\mathcal S_C^{(r\text{-br})}:=\max_{\mathcal B\subseteq[N],\,|\mathcal B|=r}\mathcal S_C^{(\mathcal B)} .
\end{equation}
As before, it suffices to consider deterministic encodings without $\lambda$.

\subsection{Classical communication with a coalition of $r$ senders}
In the third classical scenario, a coalition $\mathcal C\subseteq[N]$ of $r=|\mathcal C|$ senders, $2\le r\le N-1$, pool their inputs before the communication. Each member of the coalition still sends a single bit to Bob, but the $r$ bits $\vec m_{\mathcal C}=(m_n)_{n\in\mathcal C}$ may be chosen jointly as a function of all the inputs $\vec x_{\mathcal C}=(x_n)_{n\in\mathcal C}$ of the coalition. The remaining senders, $n\in\mathcal R:=[N]\setminus\mathcal C$, act independently, so that
\bea\label{p_coalition}
p(z|\vec x)&=&\sum_\lambda\pi(\lambda)\sum_{\vec m}p_d(z|\vec m,\lambda)\,p_e(\vec m_{\mathcal C}|\vec x_{\mathcal C},\lambda)\nonumber\\
&&\times\prod_{n\in\mathcal R}p_e(m_n|x_n,\lambda).
\eea
We denote the corresponding classical value by $\mathcal S_C^{(\mathcal C)}$ and define the value against the strongest coalition of size $r$,
\begin{equation}\label{sc_rcol_def}
\mathcal S_C^{(r\text{-col})}:=\max_{\mathcal C\subseteq[N],\,|\mathcal C|=r}\mathcal S_C^{(\mathcal C)} .
\end{equation}
For $r=N$, all senders collaborate and the receiver effectively receives an $N$-bit message about the whole input string, which we do not consider. A coalition is a special case of broadcasting by the same senders, in which the non-broadcasting senders ignore the broadcast inputs, so that $\mathcal S_C^{(\mathcal C)}\le\mathcal S_C^{(\mathcal B=\mathcal C)}$. We nevertheless treat coalitions separately, since the two models differ for $r=N-1$.

\subsection{Cooperating senders that change between runs}
The senders may also cooperate differently in different runs of the protocol. Fix the number $r$ of cooperating senders, and let the set of cooperating senders vary from run to run: in each run, the shared variable $\lambda$, distributed according to $\pi(\lambda)$ independently of the inputs, selects a set $\mathcal B(\lambda)$ of $r$ broadcasting senders together with the strategy used in that run, and all the parties, including Bob, may know it. The resulting behavior is
\begin{equation}\label{p_patterns}
p(z|\vec x)=\sum_\lambda\pi(\lambda)\,p^{\mathcal B(\lambda)}_\lambda(z|\vec x),
\end{equation}
where $p^{\mathcal B}_\lambda$ is a behavior of the form~\eqref{p_broadcast} for a fixed $\lambda$. By the linearity of the merit,
\begin{equation}\label{sc_patterns}
\mathcal S[p]=\sum_\lambda\pi(\lambda)\,\mathcal S\big[p^{\mathcal B(\lambda)}_\lambda\big]\le\max_{\lambda}\mathcal S_C^{(\mathcal B(\lambda))}\le\mathcal S_C^{(r\text{-br})},
\end{equation}
so the bound~\eqref{sc_br_def} also holds when the set of broadcasting senders changes between runs. The same argument applies to coalitions, with $\mathcal C(\lambda)$ in place of $\mathcal B(\lambda)$ and the bound~\eqref{sc_rcol_def}. Varying the cooperating senders therefore never helps.\footnote{If the choice of cooperating senders were allowed to depend on the inputs, the decision whether to broadcast would itself carry information about the inputs. Such strategies are dominated by the scenario in which every sender who may broadcast does so in every run.}

\subsection{Quantum communication}
In quantum communication, each Alice$_n$ sends a qubit described by a density matrix $\rho_{x_n}$ acting on $\mathbbm{C}^2$, and the measurement at the receiver's end is described by a set of POVM elements $\{M_{z}\}$ acting on $(\mathbbm{C}^2)^{\otimes N}$ such that $\sum_z M_{z} = \I$. No entanglement is shared among the parties. The observed probability acquires the form $ p(z|\vec{x})=\tr\left[\left(\bigotimes_{n=1}^N\rho_{x_n}\right) M_{z}\right]$.
The quantum value of a linear figure of merit, denoted by $\mathcal{S}_Q$, is given by 
\begin{equation} \label{def-SQ}
    \mathcal{S}_Q = \max_{\{\rho_{x_n}\},\{M_z\}}~\sum_{\vec{x},z}c({\vec{x},z})\tr\left[\left(\bigotimes_{n=1}^N\rho_{x_n}\right) M_{z}\right].
\end{equation}
A quantum advantage is witnessed whenever $\mathcal S_Q>\mathcal S_C$ (or $>\mathcal S_C^{(r\text{-br})}$, $>\mathcal S_C^{(r\text{-col})}$ for the stronger classical models), and its size is quantified by the ratio of the quantum and classical values.

\section{The task}\label{III}

\subsection{Description}
Each of the $N$ senders, Alice$_n$, receives two uniformly distributed bits $x_n=a_1^na_2^n\in\{0,1\}^2$, and sends a one-bit message, classical or quantum, to Bob. We collect the inputs into $\vec a_1=(a_1^1,\ldots,a_1^N)$ and $\vec a_2=(a_2^1,\ldots,a_2^N)$. Bob produces an $N$-bit output $\vec z=z_N\cdots z_2z_1\in\{0,1\}^N$. The success merit is
\bea\label{merit_mod}
\mathcal{S}(N)
&=&
\sum_{\vec z\in\{0,1\}^N}
\sum_{\{a_1^n,a_2^n\}_{n=1}^{N}}
(-1)^{
\sum_{1\leq j<k\leq N}a_2^j a_2^k
}
\nonumber\\
&&\times(-1)^{
\sum_{n=1}^{N-1}z_{N+1-n}a_2^n
+
\sum_{n=1}^{N}a_1^n +z_1}\nonumber\\
&&\times p\!\left(
\vec z\mid
a_1^1a_2^1,\ldots,a_1^Na_2^N
\right).
\eea
Note that Alice$_N$ plays a distinguished role. Her bit $a_2^N$ enters the quadratic part of the exponent, but no output bit of Bob is attached to it. The structure of the merit, in particular the quadratic sign $(-1)^{\sum_{j<k}a_2^ja_2^k}$, is inspired by the Svetlichny inequality for genuine multipartite nonlocality~\cite{Svetlichny1987,seevnick,Collins2002}.

\emph{Operational meaning---} The merit~\eqref{merit_mod} has a transparent interpretation as a guessing game. Bob's output splits into a \emph{context} $\vec z\,'=(z_N,\ldots,z_2)\in\{0,1\}^{N-1}$, which Bob may choose freely depending on the messages he receives, and a \emph{guess} $z_1$. For a given context, the target bit is the parity
\bea\label{target}
g(\vec a_1,\vec a_2,\vec z\,')&=&\sum_{n=1}^{N}a_1^n+\sum_{1\le j<k\le N}a_2^ja_2^k\nonumber\\
&&+\sum_{n=1}^{N-1}z_{N+1-n}a_2^n \pmod 2,
\eea
which depends jointly on all the inputs: the bits $a_1^n$ enter linearly, the bits $a_2^n$ enter through the number of pairs of senders with $a_2^j=a_2^k=1$, and the context determines which senders' bits $a_2^n$ are added to the parity. Bob wins if $z_1=g(\vec a_1,\vec a_2,\vec z\,')$. Since the sign in Eq.~\eqref{merit_mod} is $(-1)^{g+z_1}$, we have $\sum_{\vec z}(-1)^{g+z_1}p(\vec z|\vec a_1,\vec a_2)=P_{\rm win}(\vec a_1,\vec a_2)-P_{\rm lose}(\vec a_1,\vec a_2)$, and therefore
\begin{equation}\label{merit_bias}
\mathcal S(N)=4^N\,\big(2P_{\rm win}-1\big)=:4^N\,E,
\end{equation}
where $P_{\rm win}$ is the winning probability for uniformly distributed inputs and $E$ is the bias. The algebraic maximum of the merit is $4^N=2^{2N}$, corresponding to $E=1$. In what follows we report both merits and biases; ratios of merits and of biases coincide.

The task cannot be won by any single sender: the target $g$ depends on the bits $a_1^n$ of every sender, and these are uniformly distributed and independent. Its difficulty for classical strategies stems from the quadratic term $\sum_{j<k}a_2^ja_2^k$, which couples all pairs of senders, together with the restriction that each sender transmits a single bit.

\subsection{Quantum strategy}\label{IIIB}
In quantum communication, the first $N-1$ senders send the states
\begin{align}
\ket{\phi^{n}_{00}}
&=
\frac{\ket{0}+\ket{1}}{\sqrt{2}},
&
\ket{\phi^{n}_{10}}
&=
\frac{\ket{0}-\ket{1}}{\sqrt{2}},
\nonumber\\
\ket{\phi^{n}_{01}}
&=
\frac{\ket{0}+i\ket{1}}{\sqrt{2}},
&
\ket{\phi^{n}_{11}}
&=
\frac{\ket{0}-i\ket{1}}{\sqrt{2}},
\end{align}
where the subscript is $a_1^na_2^n$. In other words, the bit $a_2^n$ selects the basis ($X$ or $Y$) and the bit $a_1^n$ the eigenstate. The $N$th sender sends
\begin{align}
\ket{\psi^{N}_{00}}
&=
\frac{\ket{0}+e^{-i\pi/4}\ket{1}}{\sqrt{2}},
&
\ket{\psi^{N}_{10}}
&=
\frac{\ket{0}-e^{-i\pi/4}\ket{1}}{\sqrt{2}},
\nonumber\\
\ket{\psi^{N}_{01}}
&=
\frac{\ket{0}+e^{i\pi/4}\ket{1}}{\sqrt{2}},
&
\ket{\psi^{N}_{11}}
&=
\frac{\ket{0}-e^{i\pi/4}\ket{1}}{\sqrt{2}},
\end{align}
which are the eigenstates of $(X\pm Y)/\sqrt2$. All states lie on the equator of the Bloch sphere. Bob performs a measurement in the $N$-qubit GHZ basis. We label its elements by $\vec z=(z_N,\ldots,z_1)$ and define
\begin{equation}
\ket{G_{\vec z}}=
\frac{1}{\sqrt{2}}
\left(
\ket{z_Nz_{N-1}\cdots z_2 0}
+
(-1)^{z_1}
\ket{\bar z_N\bar z_{N-1}\cdots\bar z_2 1}
\right),
\end{equation}
where $\bar z_n=1-z_n$ and the $n$th tensor factor is the qubit of Alice$_n$. In Appendix~\ref{A_C}, we show that this strategy gives
\begin{equation}\label{p_quantum_main}
p(\vec z|\vec a_1,\vec a_2)=\frac{1}{2^N}\left[1+\frac{1}{\sqrt2}(-1)^{g(\vec a_1,\vec a_2,\vec z\,')+z_1}\right]
\end{equation}
for every input and output. Every output thus has the correct parity with probability $\cos^2(\pi/8)$, independently of the inputs and of the context, which yields $\mathcal S_Q(N)\ge 2^{2N-1/2}$, i.e., $E_Q\ge1/\sqrt2$.

\section{Main Result}\label{IV}

Our main result determines the classical values of the task exactly in all the classical scenarios.

\begin{thm}\label{thm:main}
For the merit $\mathcal S(N)$ in Eq.~\eqref{merit_mod}, the following hold, also in the presence of arbitrary shared randomness.
\begin{enumerate}[label=(\roman*)]
\item Without collaboration, for every $N\ge2$,
\begin{equation}\label{N_sender_cl}
\mathcal{S}_C(N)=2^{N+\lceil N/2\rceil}=
\begin{cases}
2^{3N/2}, & N\ {\rm even},\\[1mm]
2^{(3N+1)/2}, & N\ {\rm odd}.
\end{cases}
\end{equation}
\item With $r$ broadcasting senders, for every $N\ge2$, every $1\le r\le N-1$, and irrespective of which senders broadcast,
\begin{equation}\label{broad_cast}
\mathcal{S}_{C}^{(\mathcal B)}(N)=\mathcal{S}_{C}^{(r\text{-br})}(N)=2^{\,N+r+\lceil (N-r)/2\rceil} .
\end{equation}
In particular, for $r=N-1$ this is the algebraic maximum $2^{2N}$.
\item With a coalition of $r$ senders, for every $N\ge3$ and $2\le r\le N-1$,
\begin{equation}\label{col_classical}
\mathcal S_C^{(r\text{-col})}(N)=2^{\,N+r+\lceil (N-r)/2\rceil}.
\end{equation}
For $r\le N-2$, every coalition of size $r$ attains this value. For $r=N-1$, the value $2^{2N}$ is attained by every coalition containing Alice$_N$, whereas the coalition that excludes Alice$_N$ attains only
\begin{equation}\label{col_classical_N1}
\mathcal S_C^{([N-1])}(N)=2^{2N-1}.
\end{equation}
\item The quantum strategy of Sec.~\ref{IIIB} achieves
\begin{equation}\label{SQ_main}
\mathcal S_Q(N)\ge 2^{2N-1/2}.
\end{equation}
\end{enumerate}
\end{thm}
The proofs are given in Appendix~\ref{A_B} for (i), Appendix~\ref{A_D} for (ii), Appendix~\ref{A_E} for (iii) and Appendix~\ref{A_C} for (iv). In each case, we prove an upper bound valid for all classical strategies and give an explicit deterministic strategy that attains it; by linearity, shared randomness does not change these values (Sec.~\ref{II}). For instance, without collaboration, the strategy $m_n=a_1^n\oplus a_2^n$ is optimal. Since the values in (ii) and (iii) are maxima over all sets of $r$ senders, they also bound the merit when the set of cooperating senders changes between runs, by Eq.~\eqref{sc_patterns}.

\begin{table*}[t]
\centering
\renewcommand{\arraystretch}{1.6}\setlength{\tabcolsep}{8pt}
\begin{tabular}{|l|c|c|c|}
\hline
Scenario & Value $\mathcal S(N)$ & Bias $E$ & $\mathcal S_Q/\mathcal S$ \\
\hline\hline
No collaboration, $\mathcal S_C$ & $2^{N+\lceil N/2\rceil}$ & $2^{-\lfloor N/2\rfloor}$ & $\ge 2^{\lfloor N/2\rfloor-1/2}$ \\
\hline
$r$ broadcasting senders, $1\le r\le N-2$, $\mathcal S_C^{(r\text{-br})}$ & $2^{N+r+\lceil (N-r)/2\rceil}$ & $2^{-\lfloor (N-r)/2\rfloor}$ & $\ge 2^{\lfloor (N-r)/2\rfloor-1/2}$ \\
\hline
Coalition of $2\le r\le N-2$ senders, $\mathcal S_C^{(r\text{-col})}$ & $2^{N+r+\lceil (N-r)/2\rceil}$ & $2^{-\lfloor (N-r)/2\rfloor}$ & $\ge 2^{\lfloor (N-r)/2\rfloor-1/2}$ \\
\hline
Coalition $[N-1]$, $\mathcal S_C^{([N-1])}$ & $2^{2N-1}$ & $1/2$ & $\ge \sqrt2$ \\
\hline
$N-1$ broadcasting senders, or $(N-1)$-coalition $\ni$ Alice$_N$ & $2^{2N}$ & $1$ & no advantage \\
\hline\hline
Quantum (Sec.~\ref{IIIB}), $\mathcal S_Q$ & $\ge 2^{2N-1/2}$ & $\ge 1/\sqrt2$ & -- \\
\hline
\end{tabular}
\caption{Optimal classical values of the task~\eqref{merit_mod} in the different classical scenarios, the corresponding biases $E=\mathcal S/4^N$, and the advantage of the quantum strategy of Sec.~\ref{IIIB}. All classical values hold with arbitrary shared randomness and when the set of $r$ cooperating senders changes between runs. The coalition $[N-1]$ consists of all senders except Alice$_N$. Apart from this coalition, all classical values follow the single formula $\mathcal S=2^{2N-\lfloor (N-r)/2\rfloor}$, with $r=0$ without collaboration. The winning probability is $P_{\rm win}=(1+E)/2$, which equals $\cos^2(\pi/8)\approx0.854$ for the quantum strategy.}
\label{tab:main}
\end{table*}

The results are summarized in Table~\ref{tab:main}. Using $N+r+\lceil (N-r)/2\rceil=2N-\lfloor (N-r)/2\rfloor$, they take a unified form. In all scenarios except one, the optimal classical value is
\begin{equation}\label{unified}
\mathcal S=2^{2N-\lfloor (N-r)/2\rfloor},\qquad E=2^{-\lfloor (N-r)/2\rfloor},
\end{equation}
where $r$ is the number of cooperating senders, i.e., the number of broadcasting senders or the size of the coalition, and $r=0$ without collaboration. Remarkably, for $r\le N-2$, letting $r$ senders broadcast their inputs to everyone is no more useful classically than letting the same $r$ senders form a coalition, even though in the former case every sender learns the broadcast inputs. Since the quantum strategy achieves $E_Q\ge1/\sqrt2$ in all cases, we obtain the following consequences.

\emph{Unbounded advantage---} Without collaboration,
\begin{equation}\label{ratio_main}
\frac{\mathcal{S}_Q(N)}{\mathcal{S}_C(N)}
\geq
2^{\lfloor N/2\rfloor-1/2}
=
\begin{cases}
2^{N/2-1/2}, & N\ {\rm even},\\[1mm]
2^{N/2-1}, & N\ {\rm odd},
\end{cases}
\end{equation}
which grows without bound with the number of senders. In terms of winning probabilities, the quantum strategy wins with probability $\cos^2(\pi/8)$ for every $N$, whereas the optimal classical winning probability $\big(1+2^{-\lfloor N/2\rfloor}\big)/2$ approaches random guessing. The inequality sign reflects that we do not optimize the quantum strategy for $N\ge3$.

\emph{Robustness to broadcasting---} When any $r$ senders broadcast their inputs to all the others,
\begin{equation}\label{ratio_br}
\frac{\mathcal S_Q(N)}{\mathcal S^{(r\text{-br})}_C(N)}
\geq
2^{\lfloor (N-r)/2\rfloor-1/2},
\end{equation}
which is at least $\sqrt2$ for $r\le N-2$ and grows without bound with $N$ for every fixed $r$. For a single broadcasting sender and odd $N$, broadcasting does not help the classical senders at all, $\mathcal S_C^{(1\text{-br})}(N)=\mathcal S_C(N)$. The advantage disappears only for $r=N-1$: the single sender who does not broadcast then knows all the inputs and can send the target parity~\eqref{target} for the context $\vec z\,'=\vec 0$ herself.

\emph{Robustness to coalitions---} Against any coalition of $r\le N-2$ senders, the quantum advantage is at least $2^{\lfloor (N-r)/2\rfloor-1/2}\ge\sqrt2$, and it grows without bound with the number $N-r$ of senders outside the coalition. Remarkably, the advantage persists even against the coalition of all senders except Alice$_N$, for which $\mathcal S_Q/\mathcal S_C^{([N-1])}\ge\sqrt2$ for every $N$. This exceptional robustness relies on the distinguished role of Alice$_N$: since no output bit of Bob is attached to $a_2^N$, an independent Alice$_N$ cannot be helped by the context chosen by Bob. In contrast, a coalition of $N-1$ senders that contains Alice$_N$ can make the task trivial (see Appendix~\ref{A_E}). More generally, the advantage requires at least two senders acting independently of everyone else: in Appendix~\ref{A_E}, we show that if $r$ senders in total are distributed over several coalitions, the classical bias is still at most $2^{-\lfloor (N-r)/2\rfloor}$, and that two coalitions of at least two senders each can win the game with certainty. The robustness established here is therefore weaker than Svetlichny's notion of genuine multipartite nonlocality, which would require robustness against every bipartition of the senders~\cite{Svetlichny1987,seevnick,Collins2002}.

\emph{Robustness to changing cooperating senders---} By Eq.~\eqref{sc_patterns}, all these advantages persist when the set of $r$ cooperating senders is chosen anew in every run, according to any distribution independent of the inputs, and even when all the parties know which senders cooperate in a given run.

All these advantages are achieved by the same quantum strategy, which is fixed in advance and does not depend on the classical model it is compared with.
It is noteworthy that for two senders, the task~\eqref{merit_mod} coincides with the two-sender task introduced in Ref.~\cite{bhaumik} for the self-testing of Bell-basis measurements. 
% In our notation, the merit of Ref.~\cite{bhaumik} reads
% \bea\label{merit_simp}
% \mathcal{S}(2)
% &=& \sum_z
% \sum_{a^1_1,a^2_1=0}^{1}
% (-1)^{a^1_1\oplus a^2_1}
% \Big\{
% (-1)^{z_1}\nonumber\\
% &&\times\big[
% p(z|a^1_1,a^1_2=0; a^2_1,a^2_2=0)\nonumber\\
% &&
% +
% p(z|a^1_1,a^1_2=1; a^2_1,a^2_2=0)
% \big]
% \nonumber\\
% &&
% +
% (-1)^{z_2}
% \big[
% p(z|a^1_1,a^1_2=0;a^2_1,a^2_2=1)\nonumber\\
% &&-
% p(z| a^1_1,a^1_2=1;a^2_1,a^2_2=1)
% \big]
% \Big\}.
% \eea
% It coincides with Eq.~\eqref{merit_mod} for $N=2$ after exchanging the labels of the two senders and relabeling Bob's outputs as $z_2\mapsto z_1\oplus z_2$. Accordingly, the distinguished sender, who sends states rotated by $\pi/8$ in Ref.~\cite{bhaumik} and states with phases $\pm\pi/4$ here, is Alice$_1$ there and Alice$_N$ here. 
%Ref.~\cite{bhaumik} proved that the optimal quantum value of this merit is $8\sqrt2$, attained only by the Bell-basis measurement up to local unitaries. Hence $\mathcal S_Q(2)=8\sqrt2$ exactly, and with $\mathcal S_C(2)=8$ from Theorem~\ref{thm:main}, the quantum advantage for two senders is exactly $\sqrt2$. This two-sender advantage, obtained without any input on the receiver's side, shows that the Frenkel--Weiner theorem does not extend to many-to-one communication, in line with Refs.~\cite{bowles_15,chakraborty_mac25,doolittle_24}.

\emph{Noise robustness---} The advantage tolerates substantial noise. If Bob's measurement is affected by white noise, so that $p\mapsto\eta\,p+(1-\eta)/2^N$, the quantum merit becomes $\eta\,2^{2N-1/2}$, because the uniform part contributes zero to the merit. The advantage against $r$ cooperating senders therefore persists for $\eta>2^{1/2-\lfloor (N-r)/2\rfloor}$, a threshold that tends to zero as $N$ grows for fixed $r$. If instead each qubit is depolarized, $\rho\mapsto v\rho+(1-v)\I/2$, the quantum merit becomes $v^N2^{2N-1/2}$ (Appendix~\ref{A_C}), and the advantage over $\mathcal S_C(N)$ persists for $v^N>2^{1/2-\lfloor N/2\rfloor}$. The required visibility per qubit tends to $1/\sqrt2$ as $N$ grows.

\section{Conclusion and Future Problems}\label{VI}
In this work, we introduced a family of many-to-one communication tasks with $N$ senders, each sending one bit or one qubit, and a receiver without input. We determined the optimal classical value exactly and showed that a single quantum strategy, without any shared entanglement, achieves an advantage that grows without bound with $N$. In the language of a guessing game, the quantum strategy wins with probability $\cos^2(\pi/8)$ for every $N$, whereas the classical winning probability approaches $1/2$. We then strengthened the classical model by allowing shared randomness among all parties and classical cooperation among the senders before the communication. The optimal classical bias in all these scenarios is $2^{-\lfloor (N-r)/2\rfloor}$, where $r$ is the number of cooperating senders. The unbounded advantage therefore persists when any fixed number $r$ of senders broadcast their inputs to all others, an advantage of at least $\sqrt2$ persists whenever at most $N-2$ senders broadcast or form a coalition, also when the cooperating senders change from run to run, and even the coalition of all senders but Alice$_N$ cannot reproduce the quantum statistics. Notably, a single quantum strategy achieves the advantage in all these scenarios, highlighting its robustness against different forms of collaboration among the senders. For two senders, our task coincides with that of Ref.~\cite{bhaumik}, where the quantum strategy is optimal and self-tests the Bell-basis measurement.

Our work leaves several open questions. First, the optimal quantum value is known only for $N=2$; it would be interesting to determine it for $N\ge3$, and to establish whether the optimal value self-tests the $N$-qubit GHZ-basis measurement, as in Ref.~\cite{bhaumik}. Second, our advantage does not survive arbitrary bipartitions of the senders into two coalitions. Constructing many-to-one tasks whose quantum advantage is robust against every bipartition, the communication analogue of Svetlichny's genuine multipartite nonlocality, remains open, and would answer the question of Ref.~\cite{pandit26} on unbounded topology-independent advantages. Third, how does the quantum advantage scale with the dimension of the communicated systems? In particular, with the number of senders fixed, can unbounded advantages that are robust to collaboration among senders emerge as the communication dimension grows? Fourth, one could consider scenarios in which each sender shares entanglement with the receiver before the communication phase. Finally, it would be worthwhile to explore applications of these advantages in multiparty cryptography, in the certification of entangled measurements in networks, and in PBR-type foundational arguments.

\subsection*{AI statement}
The large language model Claude (Anthropic) was used to assist in proving \eqref{N_sender_cl}, checking the proofs, and improving the language and phrasing of the manuscript. 
\bibliography{ref}
\newpage
\appendix

\section{Proof of \eqref{N_sender_cl}: classical value without collaboration}\label{A_B}
As shown in Sec.~\ref{II}, the merit is linear in $p(z|\vec x)$, so shared randomness cannot increase it and it suffices to consider strategies without $\lambda$. Using Eq.~\eqref{sc}, the classical value of the merit~\eqref{merit_mod} is
\bea\label{sc_3}
&&\mathcal{S}_C(N)\nonumber\\
&&=
\max_{\{p_e(m_n|x_n)\}}
\sum_{\vec m}
\max_{\vec z}
\Bigg\{
\sum_{\{a_1^n,a_2^n\}_{n=1}^{N}}
(-1)^{
\displaystyle
\sum_{1\leq j<k\leq N}a_2^j a_2^k}\nonumber\\
&&\times(-1)^{
\sum_{n=1}^{N-1}z_{N+1-n}a_2^n
+
\sum_{n=1}^{N}a_1^n+z_1
}
\prod_{n=1}^{N}
p_e(m_n|a_1^n a_2^n)
\Bigg\}.\nonumber\\
\eea
As argued in Sec.~\ref{II}, it suffices to consider deterministic encodings
\begin{equation}
p(m_n|a_1^n,a_2^n)=\delta_{m_n,f_n(a_1^n,a_2^n)},\qquad a_1^n,a_2^n,m_n\in\{0,1\}.
\end{equation}
For a fixed message string $\vec m=(m_1,\ldots,m_N)$,
\begin{align}
T_{\vec m}(\vec z)
={}&\sum_{\substack{a_1^1,\ldots,a_1^N=0\\ a_2^1,\ldots,a_2^N=0}}^1
(-1)^{\sum_{n=1}^{N}a_1^n+\sum_{1\le j<k\le N}a_2^ja_2^k
+\sum_{n=1}^{N-1}z_{N+1-n}a_2^n+z_1}\nonumber\\
&\times\prod_{n=1}^{N}\delta_{m_n,f_n(a_1^n,a_2^n)} ,
\end{align}
so that $\mathcal S_C(N)=\max_{\{f_n\}}\sum_{\vec m}\max_{\vec z}T_{\vec m}(\vec z)$.
The product of Kronecker deltas factorizes over senders, so the sum over each $a_1^n$ can be done separately. Define
\begin{equation}
u_n(a):=\sum_{\substack{a_1=0,1\\ f_n(a_1,a)=m_n}}(-1)^{a_1}\in\{-1,0,1\},
\qquad a\in\{0,1\},
\end{equation}
where we suppress the dependence of $u_n$ on $m_n$.
Also set $\bar z_n:=z_{N+1-n}$ for $n\le N-1$ and $\bar z_N:=0$. Then
\be
T_{\vec m}(\vec z)=(-1)^{z_1}\,\widetilde T_{\vec m}(\vec z\,'),
\ee
where
\bea\label{T_gen}
\widetilde T_{\vec m}(\vec z\,')=\sum_{a_2^1,\ldots,a_2^N=0}^{1}
(-1)^{\sum_{j<k}a_2^ja_2^k+\sum_{n=1}^{N}\bar z_na_2^n}\prod_{n=1}^{N}u_n(a_2^n),\nonumber\\
\eea
with $\vec z\,'=(z_N,\ldots,z_2)$. The bit $z_1$ enters only through the overall sign, so the receiver can choose it such that $T_{\vec m}(\vec z)=|\widetilde T_{\vec m}(\vec z\,')|$. Hence
\begin{equation}
\mathcal S_C(N)=\max_{\{f_n\}}\sum_{\vec m}\max_{\vec z\,'}\big|\widetilde T_{\vec m}(\vec z\,')\big|.
\label{SC_reduced}
\end{equation}
Note that as $\vec z\,'$ ranges over $\{0,1\}^{N-1}$, $(\bar z_1,\ldots,\bar z_{N-1})$ ranges over all of $\{0,1\}^{N-1}$, while $\bar z_N=0$ is fixed.

Before going further, let us present a useful complex number identity.
\begin{lemma}\label{lem1}
$(-1)^{\binom w2}=\operatorname{Re}\big[(1-i)\,i^{\,w}\big]$
for all integers  $w\ge0 .$
\label{key_identity}
\end{lemma}
\begin{proof}
    Both sides are $4$-periodic in $w$. For the right side this holds because $i^4=1$. For the left side it holds because
\begin{equation}
\binom{w+4}{2}-\binom w2=\frac{(w+4)(w+3)-w(w-1)}{2}=4w+6
\end{equation}
is even. It therefore suffices to compare the two sides for $w=0,1,2,3$. On the left, $\binom w2=0,0,1,3$, so $(-1)^{\binom w2}=1,1,-1,-1$. On the right,
\begin{align}
w=0:&\ \operatorname{Re}[1-i]=1,\nonumber\\ 
w=1:&\ \operatorname{Re}[(1-i)i]=\operatorname{Re}[1+i]=1,\nonumber\\
w=2:&\ \operatorname{Re}[-(1-i)]=-1,\nonumber\\ 
w=3:&\ \operatorname{Re}[(1-i)(-i)]=\operatorname{Re}[-1-i]=-1,
\end{align}
which match.
\end{proof}
 
Write $a=(a_2^1,\ldots,a_2^N)\in\{0,1\}^N$ and $w(a)=\sum_n a_2^n$. Therefore,
\bea
&&\widetilde T_{\vec m}(\vec z\,')=\sum_{a\in\{0,1\}^N}(-1)^{Q(a)}\,g(a),
\eea
where
$Q(a)=\sum_{j<k}a_2^ja_2^k$ and $
g(a)=(-1)^{\sum_n\bar z_na_2^n}\prod_{n=1}^N u_n(a_2^n).$
Here $g(a)\in\mathbb R$, since it is a product of signs and of the integers $u_n(\cdot)\in\{-1,0,1\}$.

 For binary variables, $a_2^ja_2^k=1$ exactly when both equal $1$, so $Q(a)$ counts the pairs of ones among the $a_2^n$. Hence $Q(a)=\binom{w(a)}{2}$, and by Lemma \ref{lem1},
\begin{equation}
(-1)^{Q(a)}=\operatorname{Re}\big[(1-i)\,i^{\,w(a)}\big].
\end{equation}

 For real $g$ and complex $X$ one has $g\operatorname{Re}X=\operatorname{Re}(gX)$. Hence
\begin{equation}
(-1)^{Q(a)}g(a)=\operatorname{Re}\big[(1-i)\,i^{\,w(a)}g(a)\big].
\end{equation}

 The map $\operatorname{Re}$ is additive, so a finite sum of real parts is the real part of the sum. The constant $(1-i)$ is complex and therefore stays inside $\operatorname{Re}$. So we can write
\begin{equation}
\widetilde T_{\vec m}(\vec z\,')
=\operatorname{Re}\Big[(1-i)\sum_{a\in\{0,1\}^N}i^{\,w(a)}g(a)\Big].
\end{equation}

 Since $i^{w(a)}=\prod_n i^{a_2^n}$, the summand factorizes into single-variable functions,
\begin{equation}
i^{\,w(a)}g(a)=\prod_{n=1}^N h_n(a_2^n),
\qquad
h_n(x):=i^{x}\,(-1)^{\bar z_nx}\,u_n(x), 
\end{equation}
where $x\in\{0,1\}.$
The sum runs over the full product set $\{0,1\}^N$, so by distributivity
\begin{equation}
\sum_{a\in\{0,1\}^N}\prod_{n=1}^N h_n(a_2^n)
=\prod_{n=1}^N\sum_{x\in\{0,1\}}h_n(x),
\end{equation}
since expanding the right-hand side selects one term $h_n(x_n)$ from each factor, and every tuple $(x_1,\ldots,x_N)$ occurs exactly once. Because $i^0=1$ and $i^1=i$,
\begin{equation}
\sum_{x\in\{0,1\}}h_n(x)=u_n(0)+i\,(-1)^{\bar z_n}u_n(1).
\end{equation}
Therefore
\bea\label{T_P}
\widetilde T_{\vec m}(\vec z\,')&=&\operatorname{Re}\big[(1-i)\,P\big],\qquad\nonumber\\
P&=&\prod_{n=1}^{N}\Big(u_n(0)+i\,(-1)^{\bar z_n}u_n(1)\Big).
\eea
Note that this derivation uses only that the functions $u_n$ take values in $\{-1,0,1\}$; it holds for arbitrary linear coefficients $\bar z_n$.

The $n$-th factor of $P$ depends on the support $S_n=\{a:u_n(a)\ne0\}$:
\begin{itemize}
\item if $S_n=\varnothing$, the factor is $0$;
\item if $|S_n|=1$, the factor is a unit $\in\{\pm1,\pm i\}$;
\item if $|S_n|=2$, then $u_n(0),u_n(1)\in\{\pm1\}$ and the factor is $\pm1\pm i=(\text{unit})\,(1+i)$.
\end{itemize}
Hence either $P=0$, or $P=\epsilon\,(1+i)^K$ with $\epsilon$ a unit and $K=|\{n:|S_n|=2\}|\le N$.

If $K=0$, then $|\operatorname{Re}[(1-i)\epsilon]|\le1=2^{0}$. If $K\ge1$, then $(1-i)(1+i)^K=2(1+i)^{K-1}$. Since $(1+i)^2=2i$,
\begin{equation}
(1+i)^{K-1}=2^{\lfloor (K-1)/2\rfloor}\,\epsilon'\,(1+i)^{e},\qquad e\in\{0,1\},
\end{equation}
with $\epsilon'$ a unit. For $e\in\{0,1\}$ and any unit $\epsilon''$, the number $\epsilon''(1+i)^e$ is either a unit or of the form $\pm1\pm i$, so its real part has modulus at most $1$. Therefore
\begin{equation}
\big|\widetilde T_{\vec m}(\vec z\,')\big|\le 2\cdot2^{\lfloor (K-1)/2\rfloor}
=2^{\lceil K/2\rceil}\le2^{\lceil N/2\rceil}.
\label{fixed_message_bound}
\end{equation}
This also holds trivially when $P=0$. As for Eq.~\eqref{T_P}, the bound~\eqref{fixed_message_bound} holds for arbitrary linear coefficients $\bar z_n$. Each sender sends one bit, so there are $2^N$ message strings, and Eq.~\eqref{SC_reduced} gives, for every encoding strategy,
\begin{equation}
\mathcal S_C(N)\le 2^{N}\,2^{\lceil N/2\rceil}=2^{N+\lceil N/2\rceil}.
\label{upper_bound}
\end{equation}

\emph{Saturating strategy---}
Take $m_n=a_1^n\oplus a_2^n$. Then $f_n(a_1,a)=m_n$ holds only for $a_1=m_n\oplus a$, so $u_n(a)=(-1)^{m_n+a}$, and the $n$-th factor of $P$ is
\begin{equation}
(-1)^{m_n}\big(1-i(-1)^{\bar z_n}\big)=
\begin{cases}
\pm(1-i), & \bar z_n=0,\\
\pm(1+i), & \bar z_n=1.
\end{cases}
\end{equation}
Overall signs are irrelevant, since $z_1$ can be chosen to make the final value nonnegative. The $N$-th factor is $\pm(1-i)$ because $\bar z_N=0$, while $\bar z_1,\ldots,\bar z_{N-1}$ can be chosen freely. Hence we may realize any numbers $\alpha$ of factors $(1+i)$ and $\beta$ of factors $(1-i)$ with $\alpha+\beta=N$ and $\beta\ge1$. We use $(1+i)(1-i)=2$.

\emph{For even $N$,} take $\alpha=\beta=N/2$. Then $P=\pm2^{N/2}$ and
$|\widetilde T_{\vec m}|=|\operatorname{Re}[(1-i)P]|=2^{N/2}$.

\emph{For odd $N\ge3$,} take $\alpha=\tfrac{N+1}{2}$ and $\beta=\tfrac{N-1}{2}\ge1$. Then
$P=\pm2^{(N-1)/2}(1+i)$, and since $(1-i)(1+i)=2$,
$|\widetilde T_{\vec m}|=2^{(N+1)/2}$.

In all cases, $\max_{\vec z}T_{\vec m}(\vec z)=2^{\lceil N/2\rceil}$ for every one of the $2^N$ message strings, so
\begin{equation}
\sum_{\vec m}\max_{\vec z}T_{\vec m}(\vec z)=2^{N+\lceil N/2\rceil}.
\end{equation}
Together with the upper bound~\eqref{upper_bound}, this proves
\begin{equation}\label{b_22}
\mathcal S_C(N)=2^{N+\lceil N/2\rceil}.
\end{equation}
For $N=2$, this gives $\mathcal S_C(2)=8$ for the two-sender merit of Ref.~\cite{bhaumik}, since relabeling the senders and Bob's outputs does not change the classical value.

\section{Proof of \eqref{SQ_main}: quantum value}\label{A_C}

Each sender transmits a single qubit to the receiver. For the first
$N-1$ senders ($n=1,\ldots,N-1$), the encoding states are
\begin{align}
\ket{\phi^{n}_{00}}
&=
\frac{\ket{0}+\ket{1}}{\sqrt{2}},
&
\ket{\phi^{n}_{10}}
&=
\frac{\ket{0}-\ket{1}}{\sqrt{2}},
\nonumber\\
\ket{\phi^{n}_{01}}
&=
\frac{\ket{0}+i\ket{1}}{\sqrt{2}},
&
\ket{\phi^{n}_{11}}
&=
\frac{\ket{0}-i\ket{1}}{\sqrt{2}}.
\label{eq:phi_states}
\end{align}
For the $N$th sender, encoding states are
\begin{align}
\ket{\psi^{N}_{00}}
&=
\frac{\ket{0}+e^{-i\pi/4}\ket{1}}{\sqrt{2}},
&
\ket{\psi^{N}_{10}}
&=
\frac{\ket{0}-e^{-i\pi/4}\ket{1}}{\sqrt{2}},
\nonumber\\
\ket{\psi^{N}_{01}}
&=
\frac{\ket{0}+e^{i\pi/4}\ket{1}}{\sqrt{2}},
&
\ket{\psi^{N}_{11}}
&=
\frac{\ket{0}-e^{i\pi/4}\ket{1}}{\sqrt{2}}.
\label{eq:psi_states}
\end{align}
In more compact notation, the state received by Bob is
\begin{equation}
\ket{\Psi_{\vec a_1,\vec a_2}}
=
\frac{1}{2^{N/2}}
\bigotimes_{n=1}^{N}
\left(
\ket{0}
+
(-1)^{a_1^n}e^{i\theta_n}\ket{1}
\right),
\label{eq:product_state}
\end{equation}
where, we define, for every sender, the phase
\begin{equation}
\theta_n
=
\begin{cases}
\dfrac{\pi}{2}\,a_2^n,
& n=1,\ldots,N-1,\\[3mm]
-\dfrac{\pi}{4}\left(1-2a_2^N\right),
& n=N.
\end{cases}
\label{eq:theta_def}
\end{equation}
That is,
\begin{equation}
\ket{\Psi_{\vec a_1,\vec a_2}}
=
\bigotimes_{n=1}^{N-1}
\ket{\phi^{n}_{a_1^n a_2^n}}
\otimes
\ket{\psi^{N}_{a_1^N a_2^N}},
\end{equation}
where $\vec a_1=(a_1^1,\ldots,a_1^N)$ and
$\vec a_2=(a_2^1,\ldots,a_2^N)$, and the qubit of sender $n$ occupies
the $n$th tensor factor.

The receiver performs a measurement in the $N$-qubit GHZ basis. We label
its elements by $\vec z=(z_N,\ldots,z_1)$ and define
\begin{equation}
\ket{G_{\vec z}}
=
\frac{1}{\sqrt{2}}
\left(
\ket{z_Nz_{N-1}\cdots z_2\, 0}
+
(-1)^{z_1}
\ket{\bar z_N\bar z_{N-1}\cdots\bar z_2\, 1}
\right),
\label{eq:GHZ_general}
\end{equation}
where $\bar z_n=1-z_n$. These $2^N$ states form an orthonormal basis, since each computational basis string ending in $0$ appears in exactly two of them, with opposite relative signs.

 From Eq.~\eqref{eq:product_state}, the
corresponding amplitudes are
\begin{align}
&\langle z_N\cdots z_2\, 0|\Psi_{\vec a_1,\vec a_2}\rangle
=
\frac{1}{2^{N/2}}
\prod_{n=1}^{N-1}
\left[
(-1)^{a_1^n}e^{i\theta_n}
\right]^{z_{N+1-n}},
\label{eq:first_GHZ_amplitude}\\
&\langle \bar z_N\cdots\bar z_2\, 1|\Psi_{\vec a_1,\vec a_2}\rangle\nonumber\\
&=
\frac{1}{2^{N/2}}
\,(-1)^{a_1^N}e^{i\theta_N}
\prod_{n=1}^{N-1}
\left[
(-1)^{a_1^n}e^{i\theta_n}
\right]^{1-z_{N+1-n}}.
\label{eq:second_GHZ_amplitude}
\end{align}
The phase of the first amplitude is
\begin{equation}
\arg\langle z_N\cdots z_2\, 0|\Psi_{\vec a_1,\vec a_2}\rangle
=
\sum_{n=1}^{N-1}
z_{N+1-n}\left(\pi a_1^n+\theta_n\right),
\end{equation}
and the phase of the second amplitude is
\bea
&&\arg\langle \bar z_N\cdots\bar z_2\, 1|\Psi_{\vec a_1,\vec a_2}\rangle\nonumber\\
&=&
\pi a_1^N+\theta_N
+\sum_{n=1}^{N-1}
\left(1-z_{N+1-n}\right)\left(\pi a_1^n+\theta_n\right).\nonumber\\
\eea
Both amplitudes have modulus $2^{-N/2}$. Using Eqs.~\eqref{eq:GHZ_general}, \eqref{eq:first_GHZ_amplitude} and
\eqref{eq:second_GHZ_amplitude},
we therefore find
\begin{equation}
p(\vec z|\vec a_1,\vec a_2)
=
\left|
\langle G_{\vec z}|\Psi_{\vec a_1,\vec a_2}\rangle
\right|^2
=
\frac{1}{2^N}
\left[
1+(-1)^{z_1}\cos\Delta
\right],
\label{eq:p_Delta}
\end{equation}
where $\Delta$ is the phase of the second amplitude minus the phase of
the first one,
\bea
\Delta
&=&
\theta_N
+\sum_{n=1}^{N-1}\left(1-2z_{N+1-n}\right)\theta_n
+\pi a_1^N\nonumber\\
&&+\pi\sum_{n=1}^{N-1}\left(1-2z_{N+1-n}\right)a_1^n .
\eea
Since $\pi(1-2z_{N+1-n})a_1^n=\pi a_1^n-2\pi z_{N+1-n}a_1^n\equiv\pi a_1^n
\pmod{2\pi}$,
\begin{equation}
\Delta
\equiv
\Phi+\pi\sum_{n=1}^{N}a_1^n
\pmod{2\pi} ,
\end{equation}
where $\Phi:=\theta_N+\sum_{n=1}^{N-1}\left(1-2z_{N+1-n}\right)\theta_n$,
and Eq.~\eqref{eq:p_Delta} becomes
\begin{equation}
p(\vec z|\vec a_1,\vec a_2)
=
\frac{1}{2^N}
\left[
1+(-1)^{z_1+\sum_{n=1}^{N}a_1^n}\cos\Phi
\right].
\label{eq:p_general_intermediate}
\end{equation}

 Using Eq.~\eqref{eq:theta_def},
\begin{align}
\Phi
&=
-\frac{\pi}{4}\left(1-2a_2^N\right)
+\frac{\pi}{2}\sum_{n=1}^{N-1}\left(1-2z_{N+1-n}\right)a_2^n
\nonumber\\
&=
-\frac{\pi}{4}\left(1-2a_2^N\right)
+\frac{\pi}{2}\sum_{n=1}^{N-1}a_2^n
-\pi\sum_{n=1}^{N-1}z_{N+1-n}a_2^n .
\end{align}
Let
$
w=\sum_{n=1}^{N}a_2^n
$. Then
$-\frac{\pi}{4}(1-2a_2^N)+\frac{\pi}{2}\sum_{n=1}^{N-1}a_2^n
=\frac{\pi}{4}(2w-1)$, and since the last term is an integer multiple
of $\pi$,
\begin{equation}
\cos\Phi
=
(-1)^{\sum_{n=1}^{N-1}z_{N+1-n}a_2^n}
\cos\!\left(\frac{(2w-1)\pi}{4}\right).
\label{eq:cosPhi}
\end{equation}

\begin{lemma}
\be
\cos\!\left(\frac{(2w-1)\pi}{4}\right)
=
\frac{(-1)^{\binom{w}{2}}}{\sqrt2},
\qquad w=0,1,2,\ldots
\label{eq:cos_binom}
\ee
\end{lemma}
\begin{proof}
For $w=0$ and $w=1$, the left-hand side equals
$\cos(-\pi/4)=\cos(\pi/4)=1/\sqrt2$, and $\binom{0}{2}=\binom{1}{2}=0$.
Replacing $w$ by $w+2$ adds $\pi$ to the argument of the cosine and
therefore flips its sign, while
$\binom{w+2}{2}-\binom{w}{2}=2w+1$ is odd, so that
$(-1)^{\binom{w}{2}}$ also flips its sign. Eq.~\eqref{eq:cos_binom}
follows by induction.
\end{proof}

Finally, the number of pairs $j<k$ with $a_2^j=a_2^k=1$ is
$\binom{w}{2}$, i.e.
\begin{equation}
\sum_{1\leq j<k\leq N}a_2^ja_2^k=\binom{w}{2}.
\label{eq:q_binom}
\end{equation}
Combining Eqs.~\eqref{eq:p_general_intermediate}, \eqref{eq:cosPhi},
\eqref{eq:cos_binom} and \eqref{eq:q_binom}, we obtain
\begin{equation}
p(\vec z|\vec a_1,\vec a_2)
=
\frac{1}{2^N}
\left[
1+
\frac{1}{\sqrt{2}}
(-1)^{F(\vec z,\vec a_1,\vec a_2)}
\right],
\label{eq:p_quantum_general}
\end{equation}
where
\begin{equation}
F(\vec z,\vec a_1,\vec a_2)
=
\sum_{n=1}^{N}a_1^n
+\sum_{1\leq j<k\leq N}a_2^ja_2^k
+\sum_{n=1}^{N-1}z_{N+1-n}a_2^n
+z_1
\label{eq:F_def}
\end{equation}
is exactly the exponent appearing in the merit function
\eqref{merit_mod}, i.e., $F=g+z_1$ with $g$ the target parity~\eqref{target}. This proves Eq.~\eqref{p_quantum_main}.

Substituting Eq.~\eqref{eq:p_quantum_general} and  Eq.~\eqref{eq:F_def} into the merit function,
we obtain
\bea
\mathcal S(N)
&=&
\frac{1}{2^N}
\sum_{\vec z,\vec a_1,\vec a_2}
(-1)^{F(\vec z,\vec a_1,\vec a_2)}\nonumber\\
&&+
\frac{1}{2^N\sqrt{2}}
\sum_{\vec z,\vec a_1,\vec a_2}
\left[(-1)^{F(\vec z,\vec a_1,\vec a_2)}\right]^2 .
\label{eq:SN_split}
\eea

For the first term, 
\bea
&&\sum_{\vec z,\vec a_1,\vec a_2}
(-1)^{F(\vec z,\vec a_1,\vec a_2)}\nonumber\\
&=&
\sum_{\vec z,\vec a_2}
(-1)^{\sum_{j<k}a_2^ja_2^k+\sum_{n=1}^{N-1}z_{N+1-n}a_2^n+z_1}
\sum_{\vec a_1}(-1)^{\sum_{n=1}^{N}a_1^n},\nonumber\\
\eea
and the sum over $\vec a_1$ factorizes as
\begin{equation}
\sum_{\vec a_1}(-1)^{\sum_{n=1}^{N}a_1^n}
=
\prod_{n=1}^{N}\sum_{a_1^n=0}^{1}(-1)^{a_1^n}
=
\prod_{n=1}^{N}(1-1)
=0 .
\label{eq:a1_sum_zero}
\end{equation}
Therefore the first term in Eq.~\eqref{eq:SN_split} vanishes.

 Since $F$ is integer-valued,
$\left[(-1)^{F}\right]^2=1$ for every $\vec z,\vec a_1,\vec a_2$. The
string $\vec z=(z_N,\ldots,z_1)$ contains $N$ independent binary
variables, and so do $\vec a_1$ and $\vec a_2$; hence
\begin{equation}
\sum_{\vec z,\vec a_1,\vec a_2}1
=
2^N\cdot2^N\cdot2^N
=
2^{3N}.
\end{equation}

Consequently, the quantum strategy achieves
\begin{equation}
\mathcal S(N)
=
\frac{2^{3N}}{2^N\sqrt{2}}
=
2^{2N-\frac12},
\label{eq:SQ_final}
\end{equation}
so that $\mathcal S_Q(N)\ge2^{2N-1/2}$. For $N=2$, the optimality of this value follows from Ref.~\cite{bhaumik}.

\emph{Noise---}
If Bob's statistics are mixed with white noise, $p\mapsto\eta\,p+(1-\eta)/2^N$, the uniform part contributes $\frac{1-\eta}{2^N}\sum_{\vec z,\vec a_1,\vec a_2}(-1)^F=0$ by Eq.~\eqref{eq:a1_sum_zero}, and the merit becomes $\eta\,2^{2N-1/2}$. If instead each qubit is depolarized, $\ket{\cdot}\!\bra{\cdot}\mapsto v\ket{\cdot}\!\bra{\cdot}+(1-v)\I/2$, the diagonal elements of each qubit in the computational basis remain equal to $1/2$ because all states lie on the equator, while the off-diagonal element of each qubit is multiplied by $v$. The two diagonal terms of $\langle G_{\vec z}|\rho|G_{\vec z}\rangle$ are unchanged, whereas the coherence between $\ket{z_N\cdots z_20}$ and $\ket{\bar z_N\cdots\bar z_21}$, a product of one off-diagonal element per qubit, is multiplied by $v^N$. Hence $\cos\Delta\mapsto v^N\cos\Delta$ in Eq.~\eqref{eq:p_Delta}, and the merit becomes $v^N\,2^{2N-1/2}$.

\section{Proof of \eqref{broad_cast}: classical value with $r$ broadcasting senders}\label{A_D}

Let a set $\mathcal B\subseteq[N]$ of $r=|\mathcal B|$ senders, $1\le r\le N-1$, broadcast their complete inputs to the remaining senders before the message-transmission stage. We write $\mathcal R=[N]\setminus\mathcal B$ for the set of non-broadcasting senders, $k=N-r\ge1$ for their number, and
\begin{equation}
\vec y=(\vec a_1^{\,\mathcal B},\vec a_2^{\,\mathcal B})\in\{0,1\}^{2r}
\end{equation}
for the broadcast inputs. Throughout this section $N\ge2$. After the broadcast, every broadcasting sender knows $\vec y$, and every non-broadcasting sender Alice$_n$, $n\in\mathcal R$, knows $\vec y$ together with her own input $(a_1^n,a_2^n)$. A single broadcasting sender is the special case $r=1$ and needs no separate treatment.

By linearity (Sec.~\ref{II}), it suffices to consider strategies without shared randomness. As in Sec.~\ref{II}, for a fixed decoding the merit is multilinear in the encoding probabilities, and its maximum over $\vec z$ is convex. Hence it suffices to consider deterministic encodings, in which each sender sends a one-bit message to Bob,
\begin{align}
\vec m_{\mathcal B}&=F_{\mathcal B}(\vec y),\label{enc_rbr_B}\\
m_n&=f_n(\vec y,a_1^n,a_2^n),\qquad n\in\mathcal R .\label{enc_rbr_R}
\end{align}
Here $F_{\mathcal B}=(F_j)_{j\in\mathcal B}:\{0,1\}^{2r}\to\{0,1\}^{r}$ collects the bits $m_j=F_j(\vec y)$ of the broadcasting senders, each of which may depend on all of $\vec y$. For a fixed message string $\vec m=(\vec m_{\mathcal B},\vec m_{\mathcal R})$,
\begin{align}
T_{\vec m}(\vec z)
={}&
\sum_{\substack{a_1^1,\ldots,a_1^N=0\\ a_2^1,\ldots,a_2^N=0}}^1
(-1)^{\sum_{n=1}^{N}a_1^n
+\sum_{1\le j<l\le N}a_2^j a_2^l
+\sum_{n=1}^{N-1}z_{N+1-n}a_2^n
+z_1}
\nonumber\\
&\qquad\times
\delta_{\vec m_{\mathcal B},F_{\mathcal B}(\vec y)}
\prod_{n\in\mathcal R}
\delta_{m_n,f_n(\vec y,a_1^n,a_2^n)},
\label{T_broadcast_general}
\end{align}
and
\begin{equation}
\mathcal S_C^{(\mathcal B)}(N)
=
\max_{F_{\mathcal B},\{f_n\}}\sum_{\vec m}\max_{\vec z}T_{\vec m}(\vec z).
\label{SC_broadcast_general}
\end{equation}
The bit $z_1$ enters only through the overall sign $(-1)^{z_1}$.
Writing $T_{\vec m}(\vec z)=(-1)^{z_1}\widetilde T_{\vec m}(\vec z\,')$
with $\vec z\,'=(z_N,\ldots,z_2)$, we have exactly
\begin{equation}
\max_{\vec z}T_{\vec m}(\vec z)
=\max_{\vec z\,'}\big|\widetilde T_{\vec m}(\vec z\,')\big| .
\label{br_abs}
\end{equation}
As in the non-broadcasting case, we write $\bar z_n=z_{N+1-n}$ for
$n=1,\ldots,N-1$ and $\bar z_N=0$, so that the linear part of the
exponent is $\sum_{n=1}^N\bar z_na_2^n$. The coefficient of $a_2^N$ is
fixed at zero and is not controlled by the receiver, while every other coefficient $\bar z_n$, $n\le N-1$, is one of the receiver's bits.

\subsection{Decomposition over the broadcast inputs}

For a fixed message string, we fix $\vec y$ and sum over the inputs of the non-broadcasting senders first. For $n\in\mathcal R$ and $x\in\{0,1\}$, define
\begin{equation}
u_{n}^{(\vec y)}(x):=\sum_{\substack{a_1^n=0,1\\ f_n(\vec y,a_1^n,x)=m_n}}(-1)^{a_1^n}\in\{-1,0,1\},
\label{u_rbr}
\end{equation}
where the dependence on $m_n$ is left implicit. Write $b_n:=a_2^n$ for $n\in\mathcal R$, $\vec b=(b_n)_{n\in\mathcal R}\in\{0,1\}^k$, and $s:=\bigoplus_{j\in\mathcal B}a_2^j$. Since only the exponent modulo $2$ matters, we split the quadratic form as in Appendix~\ref{A_E},
\bea\label{Q_split}
\sum_{1\le j<l\le N}a_2^ja_2^l&\equiv&Q_{\mathcal B}(\vec a_2^{\,\mathcal B})+s\sum_{n\in\mathcal R}b_n\nonumber\\
&&+\,Q_{\mathcal R}(\vec b)\pmod 2,
\eea
with $Q_{\mathcal B}(\vec a_2^{\,\mathcal B})=\sum_{j<l,\;j,l\in\mathcal B}a_2^ja_2^l$ and $Q_{\mathcal R}(\vec b)=\sum_{n<n',\;n,n'\in\mathcal R}b_nb_{n'}$. Inserting Eq.~\eqref{Q_split} into Eq.~\eqref{T_broadcast_general} and carrying out the sums over $a_1^n$, $n\in\mathcal R$, we obtain
\bea\label{T_rbr}
\widetilde T_{\vec m}(\vec z\,')&=&\sum_{\vec y:\,F_{\mathcal B}(\vec y)=\vec m_{\mathcal B}}
(-1)^{\sum_{j\in\mathcal B}a_1^j+Q_{\mathcal B}(\vec a_2^{\,\mathcal B})+\sum_{j\in\mathcal B}\bar z_ja_2^j}\nonumber\\
&&\times\, G^{(\vec y)}_{\vec m_{\mathcal R}}(\vec z\,'),
\eea
where
\bea\label{G_rbr}
&&G^{(\vec y)}_{\vec m_{\mathcal R}}(\vec z\,')\nonumber\\
&:=&\sum_{\vec b\in\{0,1\}^k}
(-1)^{Q_{\mathcal R}(\vec b)+\sum_{n\in\mathcal R}(s+\bar z_n)b_n}\nonumber\\
&&\times\prod_{n\in\mathcal R}u_n^{(\vec y)}(b_n).
\eea

\subsection{Bound for a fixed broadcast input}

For each fixed $\vec y$, Eq.~\eqref{G_rbr} has exactly the structure of Eq.~\eqref{T_gen} of the non-broadcasting case, with the $k$ variables $b_n$, sender functions $u_n^{(\vec y)}$ that take values in $\{-1,0,1\}$, and linear coefficients $s+\bar z_n$. The derivation of Eq.~\eqref{T_P} from Eq.~\eqref{T_gen} used only that the sender functions take values in $\{-1,0,1\}$, and not the values of the linear coefficients. It therefore applies verbatim and gives
\bea\label{P_rbr}
G^{(\vec y)}_{\vec m_{\mathcal R}}(\vec z\,')
&=&\operatorname{Re}\big[(1-i)\,P^{(\vec y)}_{\vec m_{\mathcal R}}\big],\nonumber\\
P^{(\vec y)}_{\vec m_{\mathcal R}}
&=&\prod_{n\in\mathcal R}\Big(u_n^{(\vec y)}(0)+i\,(-1)^{s+\bar z_n}u_n^{(\vec y)}(1)\Big).\nonumber\\
\eea
As in the non-broadcasting case, the $n$-th factor of $P^{(\vec y)}_{\vec m_{\mathcal R}}$ depends on the support $\operatorname{supp}u_n^{(\vec y)}=\{x:u_n^{(\vec y)}(x)\neq0\}$:
\begin{itemize}
\item if $\operatorname{supp}u_n^{(\vec y)}=\varnothing$ for some $n$, the factor is $0$
and $G^{(\vec y)}_{\vec m_{\mathcal R}}=0$;
\item if $|\operatorname{supp}u_n^{(\vec y)}|=1$, the factor is a unit $\in\{\pm1,\pm i\}$;
\item if $|\operatorname{supp}u_n^{(\vec y)}|=2$, the factor is $\pm1\pm i=(\text{unit})\,(1+i)$.
\end{itemize}
Let $K=K(\vec y,\vec m_{\mathcal R})$ be the number of senders $n\in\mathcal R$ with
$|\operatorname{supp}u_n^{(\vec y)}|=2$. Then either $P^{(\vec y)}_{\vec m_{\mathcal R}}=0$ or
$P^{(\vec y)}_{\vec m_{\mathcal R}}=\epsilon\,(1+i)^K$ with $\epsilon$ a unit, and the
argument leading to Eq.~\eqref{fixed_message_bound} gives
\begin{equation}\label{G_rbr_bound}
\big|G^{(\vec y)}_{\vec m_{\mathcal R}}(\vec z\,')\big|\le2^{\lceil K/2\rceil}\le2^{\lceil k/2\rceil}
\end{equation}
for every $\vec y$, $\vec m_{\mathcal R}$ and $\vec z\,'$, since $K\le k$. The bound is uniform in the linear coefficients $s+\bar z_n$. Therefore it does not matter that these depend on $\vec y$ through $s$, or whether Alice$_N$ belongs to $\mathcal B$ or to $\mathcal R$; in the latter case the coefficient of $b_N$ is $s$, which the receiver does not control.

\subsection{Upper bound}

From Eqs.~\eqref{T_rbr} and~\eqref{G_rbr_bound} and the triangle inequality,
\bea\label{T_rbr_max}
\max_{\vec z\,'}\big|\widetilde T_{\vec m}(\vec z\,')\big|
&\le&\sum_{\vec y\in F_{\mathcal B}^{-1}(\vec m_{\mathcal B})}\max_{\vec z\,'}\big|G^{(\vec y)}_{\vec m_{\mathcal R}}(\vec z\,')\big|\nonumber\\
&\le&\big|F_{\mathcal B}^{-1}(\vec m_{\mathcal B})\big|\,2^{\lceil k/2\rceil}.
\eea
The preimages $F_{\mathcal B}^{-1}(\vec m_{\mathcal B})$ partition $\{0,1\}^{2r}$, so $\sum_{\vec m_{\mathcal B}}|F_{\mathcal B}^{-1}(\vec m_{\mathcal B})|=4^r$, and there are $2^k$ strings $\vec m_{\mathcal R}$. Hence, by Eqs.~\eqref{SC_broadcast_general}, \eqref{br_abs} and~\eqref{T_rbr_max},
\bea\label{SC_rbr_upper}
\mathcal S_C^{(\mathcal B)}(N)&\le&\sum_{\vec m_{\mathcal R}}\sum_{\vec m_{\mathcal B}}\big|F_{\mathcal B}^{-1}(\vec m_{\mathcal B})\big|\,2^{\lceil k/2\rceil}\nonumber\\
&=&2^k\,4^r\,2^{\lceil k/2\rceil}=2^{\,N+r+\lceil (N-r)/2\rceil}.
\eea
Only the partition property of the preimages enters, so Eq.~\eqref{SC_rbr_upper} holds for every encoding $F_{\mathcal B}$ of the broadcasting senders and for every set $\mathcal B$ of size $r$.

\subsection{Saturating strategy}\label{A_D_sat}

Fix any $j_0\in\mathcal B$ and consider the deterministic strategy
\begin{align}
m_{j_0}&=\bigoplus_{j\in\mathcal B}a_1^j\oplus Q_{\mathcal B}(\vec a_2^{\,\mathcal B}),\nonumber\\
m_j&=0,\qquad j\in\mathcal B\setminus\{j_0\},\nonumber\\
m_n&=a_1^n\oplus\big(s\,a_2^n\big),\qquad n\in\mathcal R,
\label{broadcast_tight_strategy}
\end{align}
with $s=\bigoplus_{j\in\mathcal B}a_2^j$ and $Q_{\mathcal B}$ taken modulo $2$. Each bit depends only on information available to its sender. For a single broadcasting sender, $\mathcal B=\{i\}$, the strategy reads $m_i=a_1^i$ and $m_n=a_1^n\oplus(a_2^ia_2^n)$ for $n\neq i$.

For this strategy, $u_n^{(\vec y)}(x)=(-1)^{m_n+sx}$ for $n\in\mathcal R$. In Eq.~\eqref{G_rbr} the term $s\,b_n$ from the encoding cancels the coefficient $s$ from the quadratic form, so
\bea\label{G_sat}
&&G^{(\vec y)}_{\vec m_{\mathcal R}}(\vec z\,')\nonumber\\
&=&(-1)^{\sum_{n\in\mathcal R}m_n}\operatorname{Re}\Big[(1-i)\prod_{n\in\mathcal R}\big(1+i\,(-1)^{\bar z_n}\big)\Big],\nonumber\\
\eea
which is independent of $\vec y$. The receiver sets $\bar z_j=0$ for all $j\in\mathcal B$: this is automatic for $j=N$, and for $j\neq N$ the bit $\bar z_j=z_{N+1-j}$ is his to choose. Then for every $\vec y\in F_{\mathcal B}^{-1}(\vec m_{\mathcal B})$ the prefactor in Eq.~\eqref{T_rbr} equals $(-1)^{m_{j_0}}$, so all terms of the sum over $\vec y$ add coherently,
\begin{equation}
\widetilde T_{\vec m}(\vec z\,')=(-1)^{m_{j_0}}\,\big|F_{\mathcal B}^{-1}(\vec m_{\mathcal B})\big|\,G^{(\vec y)}_{\vec m_{\mathcal R}}(\vec z\,').
\label{T_sat}
\end{equation}
The $n$-th factor of the product in Eq.~\eqref{G_sat} is $(1+i)$ for $\bar z_n=0$ and $(1-i)$ for $\bar z_n=1$. The receiver controls $\bar z_n$ for every $n\in\mathcal R\setminus\{N\}$, while, if $N\in\mathcal R$, the factor of Alice$_N$ is $(1+i)$. He chooses $\lceil k/2\rceil$ factors $(1+i)$ and $\lfloor k/2\rfloor$ factors $(1-i)$, which is always possible since $\lceil k/2\rceil\ge1$. Using $(1+i)(1-i)=2$, the argument of $\operatorname{Re}$ in Eq.~\eqref{G_sat} equals $2^{k/2}(1-i)$ for even $k$ and $2^{(k+1)/2}$ for odd $k$, so in both cases $|G^{(\vec y)}_{\vec m_{\mathcal R}}|=2^{\lceil k/2\rceil}$. By Eqs.~\eqref{br_abs} and~\eqref{T_sat},
\begin{equation}
\max_{\vec z}T_{\vec m}(\vec z)=\big|F_{\mathcal B}^{-1}(\vec m_{\mathcal B})\big|\,2^{\lceil k/2\rceil}
\end{equation}
for every message string $\vec m$. Summing over $\vec m$ as in Eq.~\eqref{SC_rbr_upper} gives $2^k\,4^r\,2^{\lceil k/2\rceil}$, which saturates Eq.~\eqref{SC_rbr_upper} for every $1\le r\le N-1$ and every set $\mathcal B$ of size $r$.

\emph{Other saturating strategies---} The bound can also be attained in other ways. For $2\le r\le N-2$, i.e., $k\ge2$, the broadcasting senders can use the coalition strategy~\eqref{collab_strategy} with $\mathcal C=\mathcal B$, while the non-broadcasting senders send $m_n=a_1^n$; by the case $k\ge2$ of Appendix~\ref{A_E}, this attains $2^{N+r+\lceil k/2\rceil}$. For $r=N-1$, i.e., $\mathcal R=\{n^*\}$, the sender Alice$_{n^*}$ knows all the inputs and can send the target parity~\eqref{target} for the context $\vec z\,'=\vec0$,
\begin{equation}
m_{n^*}=\bigoplus_{n=1}^Na_1^n\oplus\bigoplus_{1\le j<l\le N}a_2^ja_2^l .
\end{equation}
If Bob outputs $\vec z\,'=\vec 0$ and $z_1=m_{n^*}$, he wins in every run, which gives the algebraic maximum $2^{2N}=2^{N+(N-1)+\lceil 1/2\rceil}$.

Therefore, for every $1\le r\le N-1$ and every set $\mathcal B$ of size $r$,
\bea\label{SC_rbr_exact}
\mathcal S_C^{(\mathcal B)}(N)=\mathcal S_C^{(r\text{-br})}(N)&=&2^{\,N+r+\lceil (N-r)/2\rceil}\nonumber\\
&=&2^{\lceil (3N+r)/2\rceil},
\eea
which proves Eq.~\eqref{broad_cast}. In particular, for a single broadcasting sender, irrespective of which sender broadcasts,
\begin{equation}
\mathcal S_C^{(1\text{-br})}(N)
=2^{N+1+\lceil(N-1)/2\rceil}
=
\begin{cases}
2^{3N/2+1}, & N\ {\rm even},\\[1mm]
2^{(3N+1)/2}, & N\ {\rm odd}.
\end{cases}
\label{SC_broadcast_exact}
\end{equation}

\section{Proof of \eqref{col_classical} and \eqref{col_classical_N1}: classical value with a coalition}\label{A_E}

Let $\mathcal C\subseteq[N]$ with $|\mathcal C|=r$, $2\le r\le N-1$, be the collaborating senders,
$\mathcal R=[N]\setminus\mathcal C$ the remaining ones, and $k:=N-r\ge1$. The coalition may or may not contain Alice$_N$. The collaborating senders have joint access to their
inputs $\vec a_i^{\,\mathcal C}=(a_i^j)_{j\in\mathcal C}$, $i=1,2$, before
sending their $r$-bit messages
$\vec m_{\mathcal C}=(m_j)_{j\in\mathcal C}$. The remaining senders act
independently. As before, it suffices to consider deterministic
encodings without shared randomness,
\begin{align}
\vec m_{\mathcal C}&=F_{\mathcal C}\big(\vec a_1^{\,\mathcal C},\vec a_2^{\,\mathcal C}\big),\\
m_n&=f_n(a_1^n,a_2^n),\qquad n\in\mathcal R.
\end{align}
For a fixed message string $\vec m=(\vec m_{\mathcal C},\vec m_{\mathcal R})$,
\begin{align}
T_{\vec m}(\vec z)={}&
\sum_{\substack{a_1^1,\ldots,a_1^N=0\\ a_2^1,\ldots,a_2^N=0}}^1
(-1)^{\sum_{n=1}^{N}a_1^n
+\sum_{1\le j<l\le N}a_2^ja_2^l
+\sum_{n=1}^{N-1}z_{N+1-n}a_2^n
+z_1}\nonumber\\
&\qquad\times
\delta_{\vec m_{\mathcal C},F_{\mathcal C}(\vec a_1^{\,\mathcal C},\vec a_2^{\,\mathcal C})}
\prod_{n\in\mathcal R}\delta_{m_n,f_n(a_1^n,a_2^n)},
\label{T_collab_general}
\end{align}
and, exactly as in Eqs.~\eqref{SC_reduced} and \eqref{br_abs},
\bea
\mathcal S_C^{(\mathcal C)}(N)
&=&\max_{F_{\mathcal C},\{f_n\}}\sum_{\vec m}\max_{\vec z}T_{\vec m}(\vec z)\nonumber\\
&=&\max_{F_{\mathcal C},\{f_n\}}\sum_{\vec m}\max_{\vec z\,'}\big|\widetilde T_{\vec m}(\vec z\,')\big|,
\label{SC_collab_abs}
\eea
with $T_{\vec m}(\vec z)=(-1)^{z_1}\widetilde T_{\vec m}(\vec z\,')$ and
$\vec z\,'=(z_N,\ldots,z_2)$. We again write $\bar z_n=z_{N+1-n}$ for
$n=1,\ldots,N-1$ and $\bar z_N=0$. Every $\bar z_n$ with $n\neq N$ is freely chosen by the receiver; only
$\bar z_N$ is fixed.

\subsection{Decomposition into collaborating sectors}

The Kronecker deltas factorize between $\mathcal C$ and the individual
senders of $\mathcal R$, so the sums over the $a_1^n$ can be done
separately. Define
\begin{align}
U_{\vec m_{\mathcal C}}(\vec a_2^{\,\mathcal C})
&:=\sum_{\substack{\vec a_1^{\,\mathcal C}:\ F_{\mathcal C}(\vec a_1^{\,\mathcal C},\vec a_2^{\,\mathcal C})\\=\vec m_{\mathcal C}}}(-1)^{\sum_{j\in\mathcal C}a_1^j},
\label{U_def}\\
u_n(x)&:=\sum_{\substack{a_1=0,1\\ f_n(a_1,x)=m_n}}(-1)^{a_1}\in\{-1,0,1\},
\end{align}
for $n\in\mathcal R$ and $x\in\{0,1\}$.
Write $b_n:=a_2^n$ for $n\in\mathcal R$ and
$s:=\sum_{j\in\mathcal C}a_2^j$. Splitting the quadratic form as
$\sum_{1\le j<l\le N}a_2^ja_2^l
=Q_{\mathcal C}(\vec a_2^{\,\mathcal C})+s\sum_{n\in\mathcal R}b_n+Q_{\mathcal R}(\vec b)$,
where $Q_{\mathcal C}$ and $Q_{\mathcal R}$ contain all pairs inside
$\mathcal C$ and $\mathcal R$, respectively, we get
\begin{equation}
\widetilde T_{\vec m}(\vec z\,')
=\sum_{\vec a_2^{\,\mathcal C}}
U_{\vec m_{\mathcal C}}(\vec a_2^{\,\mathcal C})\,
(-1)^{Q_{\mathcal C}(\vec a_2^{\,\mathcal C})+\sum_{j\in\mathcal C}\bar z_ja_2^j}\,
G_{\vec m_{\mathcal R}}(s),
\label{T_collab_sector}
\end{equation}
where
\begin{equation}
G_{\vec m_{\mathcal R}}(s)
:=\sum_{\vec b\in\{0,1\}^k}
(-1)^{Q_{\mathcal R}(\vec b)+\sum_{n\in\mathcal R}(s+\bar z_n)b_n}
\prod_{n\in\mathcal R}u_n(b_n)
\label{G_def}
\end{equation}
depends on $s$ only through its parity. Equation~\eqref{G_def} has
exactly the structure of Eq.~\eqref{T_gen}, with the $k$ variables
$b_n$ and linear coefficients $s+\bar z_n$. As in the broadcast case,
Eqs.~\eqref{T_P} and \eqref{fixed_message_bound}, which hold for arbitrary linear coefficients, therefore apply
verbatim:
\bea
G_{\vec m_{\mathcal R}}(s)
&=&\operatorname{Re}\Big[(1-i)\prod_{n\in\mathcal R}
\Big(u_n(0)+i\,(-1)^{s+\bar z_n}u_n(1)\Big)\Big],\nonumber\\
\big|G_{\vec m_{\mathcal R}}(s)\big|&\le & 2^{\lceil k/2\rceil},
\label{G_P}
\eea
irrespective of whether Alice$_N$ belongs to $\mathcal C$ or to $\mathcal R$.

\subsection{Upper bounds}

\emph{General upper bound---}
For fixed $\vec a_2^{\,\mathcal C}$, the sets
$\{\vec a_1^{\,\mathcal C}:F_{\mathcal C}(\vec a_1^{\,\mathcal C},\vec a_2^{\,\mathcal C})=\vec m_{\mathcal C}\}$,
for the different $\vec m_{\mathcal C}$, partition $\{0,1\}^r$. Hence,
by Eq.~\eqref{U_def},
\begin{equation}
\sum_{\vec m_{\mathcal C}}\big|U_{\vec m_{\mathcal C}}(\vec a_2^{\,\mathcal C})\big|\le2^r .
\label{U_sum}
\end{equation}
From Eqs.~\eqref{T_collab_sector} and \eqref{G_P},
\begin{equation}
\big|\widetilde T_{\vec m}(\vec z\,')\big|
\le2^{\lceil k/2\rceil}\sum_{\vec a_2^{\,\mathcal C}}
\big|U_{\vec m_{\mathcal C}}(\vec a_2^{\,\mathcal C})\big| ,
\label{T_collab_bound}
\end{equation}
which is independent of $\vec z\,'$ and of $\vec m_{\mathcal R}$.
Summing over the $2^k$ strings $\vec m_{\mathcal R}$, over
$\vec m_{\mathcal C}$ with Eq.~\eqref{U_sum}, and over the $2^r$
configurations $\vec a_2^{\,\mathcal C}$, Eq.~\eqref{SC_collab_abs}
gives, for every coalition $\mathcal C$ of size $r$,
\begin{equation}
\mathcal S_C^{(\mathcal C)}(N)\le2^k\,2^{\lceil k/2\rceil}\,2^{2r}
=2^{\,N+r+\lceil (N-r)/2\rceil}.
\label{SC_r_upper}
\end{equation}
For $k=1$, i.e., $r=N-1$, the right-hand side equals the algebraic maximum $2^{2N}$.

\emph{Improvement for $\mathcal R=\{N\}$---}
Let $r=N-1$ and $\mathcal C=[N-1]$, so that $\mathcal R=\{N\}$ and $\bar z_N=0$. Then Eq.~\eqref{G_def} reduces to
$G_{m_N}(s)=u_N(0)+(-1)^{s}u_N(1)$, which does not depend on the receiver's output. For real $x,y$ one has
$|x+y|+|x-y|=2\max\{|x|,|y|\}$, so
\begin{equation}
\big|G_{m_N}(0)\big|+\big|G_{m_N}(1)\big|\le2
\qquad\text{for each } m_N .
\label{G_k1}
\end{equation}
By Eq.~\eqref{T_collab_sector},
$|\widetilde T_{\vec m}(\vec z\,')|\le\sum_{\vec a_2^{\,\mathcal C}}
|U_{\vec m_{\mathcal C}}(\vec a_2^{\,\mathcal C})|\,|G_{m_N}(s)|$ for every $\vec z\,'$.
Summing over $\vec m_{\mathcal C}$ with Eq.~\eqref{U_sum}, and using
that exactly $2^{r-1}$ configurations $\vec a_2^{\,\mathcal C}$ have
each parity of $s$,
\bea
\sum_{\vec m}\max_{\vec z\,'}\big|\widetilde T_{\vec m}(\vec z\,')\big|
&\le &2^r\cdot2^{r-1}\sum_{m_N}\Big(\big|G_{m_N}(0)\big|+\big|G_{m_N}(1)\big|\Big)\nonumber\\
&\le&2^{2r+1},
\eea
where the last step uses Eq.~\eqref{G_k1}. Hence
\begin{equation}
\mathcal S_C^{([N-1])}(N)\le2^{2N-1}.
\label{SC_N1_upper}
\end{equation}

\subsection{Saturating strategy}

Label the members of the coalition as $j_1,\ldots,j_r$, in such a way that $j_r=N$ whenever $N\in\mathcal C$. Then $\bar z_{j_1},\ldots,\bar z_{j_{r-1}}$ are always chosen freely by the receiver. The collaborating senders send
\bea
&&m_{j_1}=\bigoplus_{l=1}^ra_1^{j_l},\qquad m_{j_2}=\bigoplus_{l=1}^ra_2^{j_l},\qquad \nonumber\\
&&m_{j_{l+2}}=a_2^{j_l}\quad(l=1,\ldots,r-2),
\label{collab_strategy}
\eea
(for $r=2$ only $m_{j_1},m_{j_2}$), and the non-collaborating senders send
$m_n=a_1^n$, $n\in\mathcal R$, so that $u_n(x)=(-1)^{m_n}$.

Given $\vec m_{\mathcal C}$, $U_{\vec m_{\mathcal C}}\neq0$ only on the
two configurations with $a_2^{j_l}=m_{j_{l+2}}$ for $l\le r-2$ and
$a_2^{j_{r-1}}\oplus a_2^{j_r}=d:=m_{j_2}\oplus\bigoplus_{l\le r-2}m_{j_{l+2}}$. Both
have $s\equiv m_{j_2}$ and $U_{\vec m_{\mathcal C}}=2^{r-1}(-1)^{m_{j_1}}$, so
Eqs.~\eqref{T_collab_sector} and \eqref{G_P} give
\begin{equation}
\big|\widetilde T_{\vec m}(\vec z\,')\big|
=2^{r-1}\,|X|\,\big|\operatorname{Re}\big[(1-i)\,\Pi_{\mathcal R}\big]\big|,
\label{T_collab_saturating}
\end{equation}
where $X$ is the sum of
$(-1)^{Q_{\mathcal C}(\vec a_2^{\,\mathcal C})+\sum_{j\in\mathcal C}\bar z_ja_2^j}$
over the two configurations and
$\Pi_{\mathcal R}:=\prod_{n\in\mathcal R}\big(1+i\,(-1)^{m_{j_2}+\bar z_n}\big)$.

The two configurations differ only in $c:=a_2^{j_{r-1}}$, with
$a_2^{j_r}=c\oplus d$. Up to a $c$-independent constant, the exponent of
$X$ is $c\,(c\oplus d)+\bar z_{j_{r-1}}c+\bar z_{j_r}(c\oplus d)$; here we used that $c+(c\oplus d)\equiv d \pmod 2$, so the cross terms between $\{j_{r-1},j_r\}$ and the other coalition members do not depend on $c$. For
$\bar z_{j_{r-1}}=1\oplus d$ and $\bar z_{j_r}=0$, which is admissible also when $j_r=N$, this exponent is even for both values
of $c$, so $|X|=2$.

Each factor of $\Pi_{\mathcal R}$ is $(1+i)$ or $(1-i)$, and the
receiver controls all of them except the one with $n=N$, if $N\in\mathcal R$.

\emph{Case $k\ge2$---} The receiver realizes
$\lceil k/2\rceil$ factors $(1+i)$ and $\lfloor k/2\rfloor$ factors
$(1-i)$, which is possible whatever the fixed factor is, since both
numbers are at least $1$. Then $\Pi_{\mathcal R}=2^{k/2}$ for even $k$
and $2^{(k-1)/2}(1+i)$ for odd $k$, so
$\operatorname{Re}[(1-i)\Pi_{\mathcal R}]=2^{\lceil k/2\rceil}$. Every
one of the $2^N$ message strings thus gives
$\max_{\vec z}T_{\vec m}(\vec z)=2^{r+\lceil k/2\rceil}$, and the sum
$2^{N+r+\lceil k/2\rceil}$ saturates Eq.~\eqref{SC_r_upper}, for every coalition $\mathcal C$.

\emph{Case $k=1$ with $N\in\mathcal C$---} Now $\mathcal R=\{n\}$ with $n\neq N$, and the receiver chooses $\bar z_n=m_{j_2}$, so that $\Pi_{\mathcal R}=1+i$ and $\operatorname{Re}[(1-i)\Pi_{\mathcal R}]=2$. Every message string gives $2^{r+1}=2^N$, and the sum equals the algebraic maximum $2^{2N}$, which saturates Eq.~\eqref{SC_r_upper}. For example, for $N=3$ and $\mathcal C=\{2,3\}$, the coalition sends $\alpha=a_1^2\oplus a_1^3\oplus a_2^2a_2^3$ and $\beta=a_2^2\oplus a_2^3$, Alice$_1$ sends $a_1^1$, and the receiver outputs $z_2=0$, $z_3=\beta$ and $z_1=a_1^1\oplus\alpha$; one checks that $z_1$ equals the target parity~\eqref{target} for every input.

\emph{Case $k=1$ with $\mathcal R=\{N\}$---} Now $\Pi_{\mathcal R}=1+i(-1)^{m_{j_2}}$, so
$\operatorname{Re}[(1-i)\Pi_{\mathcal R}]$ equals $2$ for $m_{j_2}=0$ and
$0$ for $m_{j_2}=1$. The $2^{N-1}$ strings with $m_{j_2}=0$ each give
$2^{r+1}=2^N$, and the sum $2^{2N-1}$ saturates
Eq.~\eqref{SC_N1_upper}.

Combining the upper bounds and the saturating strategies, we obtain
\begin{equation}
\mathcal S_C^{(\mathcal C)}(N)=
\begin{cases}
2^{\,N+r+\lceil (N-r)/2\rceil}, & 2\le r\le N-2,\ \text{any }\mathcal C,\\[1mm]
2^{2N}, & r=N-1,\ N\in\mathcal C,\\[1mm]
2^{2N-1}, & \mathcal C=[N-1],
\end{cases}
\label{SC_collab_exact}
\end{equation}
and therefore $\mathcal S_C^{(r\text{-col})}(N)=\max_{|\mathcal C|=r}\mathcal S_C^{(\mathcal C)}(N)=2^{N+r+\lceil (N-r)/2\rceil}$ for all $2\le r\le N-1$, which proves Eqs.~\eqref{col_classical} and \eqref{col_classical_N1}.

Note that, for $r=1$ there is no collaboration. The upper bound~\eqref{SC_r_upper} remains valid for $r=1$, but it is tight only for odd $N$; the exact value is $\mathcal S_C(N)=2^{N+\lceil N/2\rceil}$, consistent with \eqref{b_22}. The saturating strategy~\eqref{collab_strategy} requires $r\ge2$, because the coalition must send both the parity of its bits $a_1^j$ and the parity of its bits $a_2^j$.

Suppose that $r$ senders in total are partitioned into disjoint coalitions $\mathcal C_1,\ldots,\mathcal C_L$, each with at least two members, and that the remaining $k=N-r$ senders act independently. The argument above applies with $U_{\vec m_{\mathcal C}}$ replaced by the product $\prod_{l=1}^LU_{\vec m_{\mathcal C_l}}$ and $s$ by the total number of ones among the bits $a_2^j$ of all coalition members, since the cross terms between different coalitions are absorbed into $Q_{\mathcal C}$. Eq.~\eqref{U_sum} holds for each coalition separately, and Eq.~\eqref{SC_r_upper} becomes
\begin{equation}
\mathcal S_C\le 2^{2N-k+\lceil k/2\rceil}=2^{2N-\lfloor (N-r)/2\rfloor}.
\end{equation}
Hence the quantum strategy retains an advantage of at least $\sqrt2$ whenever at least two senders act independently of everyone else. Conversely, if $r=N$ and $L\ge2$, the classical senders can win with certainty: coalition $\mathcal C_l$ sends $\alpha_l=\bigoplus_{j\in\mathcal C_l}a_1^j\oplus Q_{\mathcal C_l}(\vec a_2^{\,\mathcal C_l})$ and $\beta_l=\bigoplus_{j\in\mathcal C_l}a_2^j$, and the receiver sets all context bits to zero and outputs $z_1=\bigoplus_l\alpha_l\oplus\bigoplus_{l<l'}\beta_l\beta_{l'}$, which equals the target parity because $\sum_{j<k}a_2^ja_2^k\equiv\sum_lQ_{\mathcal C_l}+\sum_{l<l'}\beta_l\beta_{l'}\pmod 2$. The advantage of our task is therefore not robust against all bipartitions of the senders.

\end{document}